\pdfoutput=1
\documentclass[10pt,twocolumn]{article}
\usepackage[margin=2cm]{geometry}
\usepackage[T1]{fontenc}
\usepackage{graphicx,booktabs,amsmath,siunitx}
\usepackage[super,comma,sort&compress]{natbib}
\usepackage[hidelinks]{hyperref}

\title{Invalid comparisons and unrealizable controllers in the HydroGym platform for fluid dynamics}
\author{S. Litvinov, D. Bulgarini, L. Krieg, L. Amoudruz, T. Trabacchin and P. Koumoutsakos\thanks{petros@seas.harvard.edu}\\[1ex]
\small Computational Science and Engineering Laboratory,\\
\small Harvard John A. Paulson School of Engineering and Applied Sciences,\\
\small 19 Oxford St, Cambridge, MA 02138, USA}
\date{\small Comment on C. Lagemann et al., ``The HydroGym reinforcement learning platform for fluid dynamics'',\\
\textit{Nature} \url{https://doi.org/10.1038/s41586-026-10917-6} (2026)}

\begin{document}
\maketitle

Lagemann et al.\cite{lagemann2026} present \textit{HydroGym}, a platform for reinforcement learning (RL) in fluid dynamics, as ``a common, extensible foundation for reproducible research''.
The Article motivates the study by the prospect that advances in flow control ``could dramatically improve energy efficiency globally, for example, reducing fuel consumption in the aviation industry by up to 15\% through active drag reduction''.
The Article's central demonstration is a zero-shot transfer: a control policy of idealized wall blowing and suction is first trained in a turbulent channel to reduce skin friction and then deployed, without retraining, on a wing.
The claimed reduction of the total drag is attributed to the mechanism of ``reorganization of turbulent wakes''.
We examined the Article and the published code and challenge its key claims.
We find that the reported advantage over opposition control (OC) is based on a comparison under different flow conditions. Under matched conditions, the RL policy reduces the total drag of the wing about as much as OC while using much larger wall velocities and abrupt, unphysical changes between most consecutive actions.
The results of the Article are not reproducible from the released material, contradicting the claim of a common, trustworthy benchmark for the fluid-mechanics community.

The zero-shot transfer compares the RL policy with OC\cite{choi1994}. They are both applied to a NACA0012 wing at $\mathrm{Re}_c = \num{2e5}$ ($\mathrm{Re}_\tau = 52$--$225$ over the actuated region). The RL policy was first trained in a turbulent channel flow at $\mathrm{Re}_\tau = 206$. On the wing, the Article reports larger reductions in skin friction and total drag than for OC (Table~\ref{tab:drag}), and concludes that their policy ``substantially outperforms \ldots{} opposition control''.
We note that the uncontrolled, OC and uniform-blowing results of Fig.~4d of the Article are identical, to the digit, to those of Table~3 of Wang et al.\cite{wang2025}.
These results were obtained with a 30-mode tripping force, while the RL policy was run with the 60-mode tripping force.
This mismatch is visible in Fig.~4d, where the skin friction of the reported RL case already
lies below that of the other cases, even upstream of the actuated region, where no control acts.

\begin{figure*}[t]
\centering
\includegraphics[width=\textwidth]{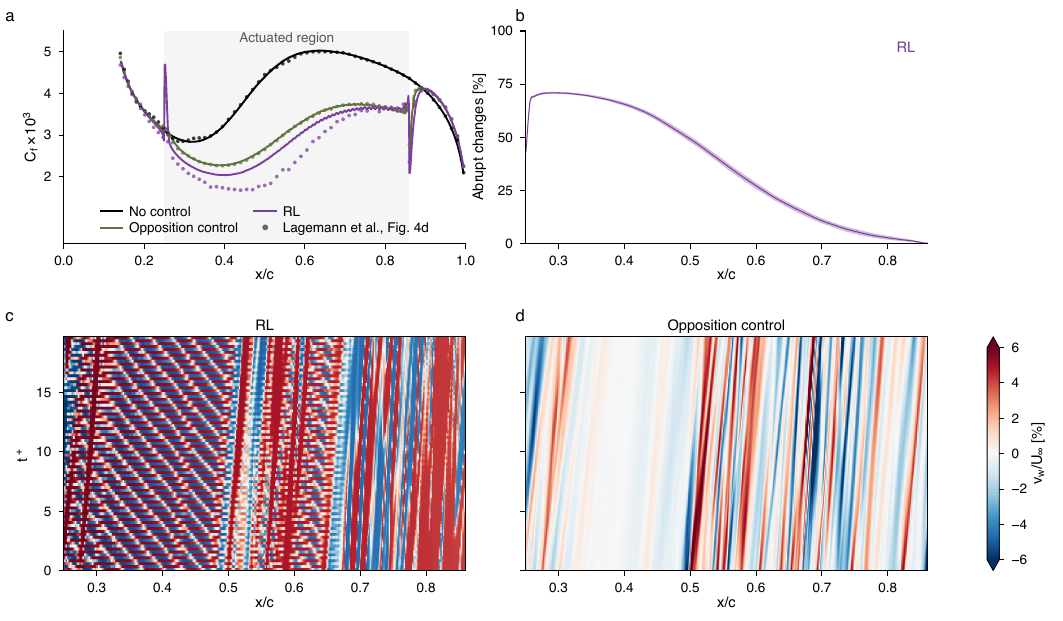}
\caption{RL and OC on the wing with the same 30-mode tripping force.
\textbf{a},~Skin friction on the suction side, mean over $t = 31$--$51\,c/U_\infty$; bands, $95\%$ intervals over 16 flow realizations; dots, Fig.~4d of ref.~\citenum{lagemann2026}; shading, the actuated region.
\textbf{b},~Percentage of actions at which the wall velocity of RL changes by more than its bound, that is, by more than half of its range; mean over 16 flow realizations, $t = 35$--$37\,c/U_\infty$; shading, $95\%$ interval, at most $\pm 1.5$. For OC it is below $0.4\%$.
\textbf{c},\textbf{d},~Wall velocity of RL (\textbf{c}) and OC (\textbf{d}) along the chord at mid-span, against time, in one flow realization; $t^+$ in the wall units of $x/c = 0.4$.
RL is the authors' policy, used as described in the Article (Methods); OC is eq.~2.3 of ref.~\citenum{wang2025}.}
\label{fig:onetrip}
\end{figure*}

We compared the two control methods under the same 30-mode tripping force, using the policy provided by the authors.
Under these conditions, the RL policy and OC give comparable drag reductions (Table~\ref{tab:drag}).
The skin friction is much higher with a 30-mode tripping force than with the 60-mode which was used to compare with OC in the Article (Fig.~\ref{fig:onetrip}a).

\begin{table}[ht]
\centering
\caption{Drag reductions of the wing (\%).
Relative to the uncontrolled wing with the same tripping force.
Local skin friction: mean over the actuated region, $0.25 \le x/c \le 0.86$.
This work: same 30-mode tripping force for all cases, 16 flow realizations; all $95\%$ intervals are $\pm 0.2$ or smaller.
The value marked with an asterisk was obtained with an erroneous computation of the pressure drag.
}
\label{tab:drag}
\begin{tabular*}{\columnwidth}{@{\extracolsep{\fill}}lcccc@{}}
 & \multicolumn{2}{c}{Fig.~4d} & \multicolumn{2}{c}{This work} \\
\cmidrule(lr){2-3}\cmidrule(l){4-5}
 & RL & OC & RL & OC \\
\midrule
Local skin friction & 38 & -- & 30.9 & 26.9 \\
Total drag & 11.0 & $6.8^*$ & 5.7 & 5.5
\end{tabular*}
\end{table}

The skin-friction reduction of the RL policy over the actuated region is also smaller than claimed in the Article (Fig.~\ref{fig:onetrip}a, Table~\ref{tab:drag}).
Skin friction is less relevant than total drag in the context of fuel consumption. The RL policy requires a much stronger actuation amplitude on average than OC (Fig.~\ref{fig:onetrip}c,d).
The excessively high wall-normal velocity set by the RL policy lowers the wall shear locally but thickens the boundary layer and raises the pressure drag\cite{wang2025,atzori2020}, so most of the friction advantage does not translate into a total drag reduction.

The Article motivates the three-dimensional wing section as a ``real-world'' scenario.
In its setup, every node of the actuated part of the wing blows or sucks at up to 5\% of the free-stream velocity, with a new value every 0.6 viscous time units, that is, about a thousand times per convective time. For a blade at the same Reynolds number, with a chord of 3\,cm at 100\,m\,s$^{-1}$, this is a wall-normal velocity of 5\,m\,s$^{-1}$ updated at about 3\,MHz by actuators spaced 40\,\textmu m apart, orders of magnitude beyond the bandwidth and density of any existing actuator\cite{cattafesta2011,kasagi2009}.
No real surface can be built with such actuation.
We note that the Article states that ``all current HydroGym environments employ direct numerical simulation'', whereas the channel and wing cases are large-eddy simulations with turbulence models that have not been validated in such excessive blowing near the wall.
In contrast to OC, the RL policy switches its wall velocity abruptly, often from one bound to the other (Fig.~\ref{fig:onetrip}c,d).
HydroGym holds each action constant over an interval and jumps to the next one instantaneously, with no smoothing\cite{hydrogym102}, although the Article states that it ``enforces temporal smoothing on all control actions''.
In an incompressible flow, a step in the wall-normal velocity implies an impulse of wall pressure, whose computed value is an artifact of the time step of the solver rather than a physical pressure dictated by the flow.
Since the actuation power is the product of this wall pressure and the wall velocity, it cannot be estimated reliably in this environment. Hence, under the RL policy,
there is no basis for computing the energy efficiency that motivates the study.

The Article attributes the success of the zero-shot transfer to learned physics, stating that ``control priors learned in canonical flows encode reusable physical structure rather than environment-specific artifacts''. There is no evidence for such a reusable physical structure in the Article.
Over the upstream half of the actuated region, 50--70\% of the actions change the wall velocity by more than half of its range (Fig.~\ref{fig:onetrip}b,c).
The effective time scale of the control is set by the time between actions, and the behavior of the simulation is an environment-specific artifact and does not represent any causal mechanism of turbulent flows (Fig.~\ref{fig:onetrip}d).

The authors describe OC as a ``gold-standard'' controller.
However, OC is not realizable in practice, as it requires velocity measurements a short distance above the wall, and it is not the strongest baseline: feedback on the wall vorticity flux, a quantity measurable at the wall, reduces the drag of the channel by up to 40\%\cite{koumoutsakos1999}; optimal control with the same actuation as OC relaminarizes the channel\cite{bewley2001}; and spanwise forcing yields reductions of order 50\% and has been demonstrated at $\mathrm{Re}_\tau$ up to 12{,}800 with a net energy saving\cite{quadrio2009,marusic2021}.
RL policies exceeding OC in the channel, sensing at the same $y^+ = 15$ as the Article's surrogate, were also reported before the Article\cite{sonoda2023,zhou2025}.
The Article also does not cite the originators of OC\cite{choi1994}, the earlier open platforms coupling RL to flow solvers\cite{wang2022drlinfluids,weiner2022drlfoam,kurz2022relexi,shams2023gympre}, or the earlier RL drag reduction in turbulent channels\cite{sonoda2023}. Nor does the Article cite the authors' own earlier publication of HydroGym, presented at L4DC in June 2025 with five validated environments and the same interface and repository\cite{lagemann2025hydrogymL4DC}, although it states that fluid dynamics ``has lacked such infrastructure''.

In summary, the Article does not offer evidence that RL substantially outperforms OC in a zero-shot transfer case, and its results are not reproducible from the published description and released material.
The Article's showcase, the control of a wing, relies on physically unrealizable controllers and simulations with unphysical artifacts.
We find that HydroGym is not a trustworthy reference benchmark for the control of turbulence.

\section*{Methods}
All controllers act in the local wall units of the uncontrolled wing, and actions are bounded by the local friction velocity, as described in the Article.
This deployment corrects three mismatches between the Article and its released material: the tripping force is set to 30 modes; the friction velocity is fitted from the correct Reynolds number instead of that from ref.~\citenum{tanarro2020}; and the wall-tangential velocity observed by the policy had a sign mistake, which we have corrected.

\section*{Data availability}
We used HydroGym (\url{https://github.com/dynamicslab/hydrogym}) at commit 090b4ca, in the authors' container \nolinkurl{clagemann/hydrogym-nvhpc-26.1_cuda-12.9_turing_ampere}, with the environment data \nolinkurl{dynamicslab/HydroGym-environments} (Hugging Face, revision cf5ef67) and the authors' wing policy from HydroGym 1.0.2\cite{hydrogym102}.

\section*{Code availability}
Code to reproduce these findings will be made publicly available.

\section*{Author contributions}
S.L., D.B., L.K. and T.T. ran the analysis.
S.L., D.B., L.K., L.A. and T.T. interpreted the results.
S.L., D.B., L.K., L.A., T.T. and P.K. wrote the manuscript.

\section*{Competing interests}
The authors declare no competing interests.

\bibliographystyle{naturemag}
\bibliography{references}

\end{document}